\documentclass[runningheads]{llncs}
\usepackage[T1]{fontenc}
\usepackage{graphicx}
\usepackage{url}

\usepackage{multirow}
\usepackage{booktabs}
\usepackage{tabularx}
\usepackage{ragged2e}
\usepackage{caption}

\usepackage{amsmath}
\usepackage{amsfonts}
\usepackage{euscript}
\usepackage{amssymb}

\usepackage{algorithm}
\usepackage{algpseudocode}

\makeatletter
\def\BState{\State\hskip-\ALG@thistlm}
\makeatother

\algnewcommand\algorithmicforeach{\textbf{for each}}
\algdef{S}[FOR]{ForEach}[1]{\algorithmicforeach\ #1\ \algorithmicdo}

\usepackage{courier}
\usepackage{listings}
\begin{document}
\title{Stability-Aware Architecture-Based Self-Adaptation using Probabilistic Model Checking of Stochastic Games}
\titlerunning{Stability-Aware Architecture-Based Self-Adaptation}
%
\author{Maria Salama\inst{1}\orcidID{0000-0002-3184-683X} \and
Rami Bahsoon\inst{1}\orcidID{0000-0002-1139-5795}}
\authorrunning{M. Salama et al.}
%
\institute{
School of Computer Science, University of Birmingham, UK\\
\email{\{m.salama,r.bahsoon\}@bham.ac.uk}}
\maketitle              
\begin{abstract}
Self-adaptive software architectures are designed to satisfy quality of service (QoS) requirements continuously at runtime whilst maintaining the quality of the adaptation process itself. Achieving both concerns jointly---what we term \textit{architectural stability}---requires reasoning about QoS provision and quality of adaptation as interdependent dimensions, yet no formal mechanism exists for synthesising adaptation strategies that address them in a unified, formally grounded manner. We propose a stability-aware self-adaptation approach based on probabilistic model checking of stochastic multi-player games (SMGs), in which the self-adaptive system and its environment are modelled as a two-player game and rPATL multi-objective queries over long-run rewards are used to synthesise adaptation strategies for QoS requirements. Quality of adaptation is assessed empirically using established stability metrics: adaptation frequency, adaptation overhead, resource overshoot, and response time satisfaction rate as an indicator of settling behaviour. Implemented in PRISM-games~2.0 and evaluated using the RUBiS benchmark under the World Cup~1998 workload trend, the synthesised strategies satisfy all three quality requirements under adversarial workload conditions, outperform baseline self-adaptation in quality requirement satisfaction, and improve quality of adaptation across established stability metrics.

\end{abstract}

\section{Introduction}
\label{sec_introduction}
Self-adaptive software architectures are designed to manage themselves at runtime, responding autonomously to changes in workload, operating environment, and quality requirements \cite{Oreizy1999,Salehie2009,Cheng2009a,Lemos2013}. A self-adaptive architecture is expected not only to satisfy quality of service (QoS) continuously, but also to sustain the quality of the adaptation process itself \cite{Villegas2011}. In this paper, we refer to this combined concern as \textit{architectural stability}: the ability of the architecture's behaviour to maintain a fixed level of operation, or recover from operational perturbations, within specified tolerances under changing operating conditions \cite{Salama2019}.

Achieving architectural stability at runtime requires reasoning about two interdependent dimensions: QoS objectives and quality of adaptation. The former concerns the QoS requirements of the managed system, such as response time and throughput. The latter concerns the quality of adaptation of the managing system, reflected in properties such as settling behaviour, adaptation frequency, and resource overshoot \cite{Villegas2011,Salama2019}. An architecture that satisfies QoS targets but adapts excessively, overshoots repeatedly, or converges too slowly cannot be regarded as stable in an operational sense.

Despite substantial research in self-adaptive systems, architectural stability in this unified sense remains under-addressed. A systematic mapping study \cite{Salama2017a} found that no formal mechanism exists for autonomously managing trade-offs across multiple quality and adaptation attributes simultaneously at runtime. A survey of architectural stability \cite{Salama2019} identifies runtime behavioural stability as a critical but insufficiently explored concern, and prior work \cite{Salama2017b} formalised the concept of architectural stability and its properties, yet stopped short of providing formal synthesis of adaptation decisions. 

We propose a \textit{stability-aware self-adaptation} approach based on probabilistic model checking of stochastic multi-player games (SMGs) \cite{Chen2013b,Kwiatkowska2016}. The architecture and its environment are modelled as a two-player game, where the environment models uncertain and potentially adverse operating conditions. Using rPATL multi-objective queries over long-run reward properties, the approach synthesises adaptation strategies that provide formal guarantees for specified QoS objectives. In parallel, the quality of adaptation is assessed empirically using established stability metrics \cite{Villegas2011,Salama2019}: adaptation frequency, adaptation overhead, resource overshoot, and response time satisfaction rate as an indicator of settling behaviour. This two-tier design reflects a principled distinction between the managed system's quality requirements, which are formally verified, and the quality of adaptation, which is assessed empirically.

Whilst stochastic games have been applied to proactive self-adaptation \cite{Camara2014c}, existing approaches do not reason about architectural stability in this unified sense. To the best of our knowledge, this paper presents the first SMG-based mechanism for synthesising adaptation strategies with formal QoS guarantees and empirical validation of quality of adaptation, grounded in stability framework \cite{Salama2019,Salama2017a,Salama2017b}.

The contributions of this paper are as follows: (i) formulation of stability-aware self-adaptation, integrating QoS provision and quality of adaptation as two interdependent dimensions of architectural stability; (ii) SMG-based mechanism for formally synthesising adaptation strategies satisfying QoS objectives in PRISM-games~2.0, with empirical validation of quality of adaptation using established stability metrics \cite{Salama2019,Villegas2011}; and (iii) experimental evaluation using the RUBiS benchmark \cite{rubis} and the World Cup 1998 workload trend \cite{WorldCup98}, demonstrating improved quality of adaptation over baseline self-adaptation.


\section{Architectural Stability of Self-Adaptive Cloud Architectures}
\label{sec_background}
Architectural stability concerns the ability of a self-adaptive system to continuously satisfy its quality requirements whilst maintaining the quality of the adaptation process \cite{Salama2019}. It therefore comprises two interdependent dimensions: the QoS behaviour of the managed system---specifically, the continuous satisfaction of \textit{architecturally significant non-functional requirements} \cite{Lianping2013}---and the quality of the adaptation process enacted by the managing system \cite{Villegas2011}, that is, the degree to which the adaptation process converges towards its goals \cite{Villegas2011}.

The quality of adaptation can be assessed using a set of observable properties that serve as stability metrics \cite{Villegas2011,Salama2019}: (i) \emph{accuracy of adaptation} reflects how closely adaptation goals are met within given tolerances \cite{Villegas2011}; (ii) \emph{settling time} captures how rapidly the system reaches its adaptation goals \cite{Villegas2011}; (iii) \emph{resource overshoot} measures the excess resources consumed in achieving adaptation goals within a required settling time \cite{Villegas2011}; and (iv) \emph{frequency of adaptations} reflects whether the system produces a finite, discrete sequence of control actions rather than indefinitely repeating adaptations \cite{Villegas2011}. Prolonged settling times signal slow convergence, whilst excessive adaptation frequency may arise from continuously triggered adaptations driven by the need to sustain quality requirements \cite{Cheng2009a,Salehie2009,Lemos2013,Villegas2011}, compounded by adaptation latency.

Whilst the significance of these stability metrics is recognised in the literature, existing approaches to self-adaptive cloud architectures have not addressed them in a unified, formally grounded manner \cite{Salama2017a,Salama2019}. In particular, trade-offs among quality requirements at runtime have been largely neglected as a dimension of the adaptation decision process \cite{Salama2017a}. Without principled trade-off management, adaptation decisions risk optimising individual quality dimensions at the expense of overall stability, producing excessive adaptation frequency, unnecessary resource overshoot, or prolonged settling times. Trade-off management is thus a means of pursuing architectural stability: by reasoning explicitly about competing quality objectives, the adaptation process can be guided towards configurations that satisfy requirements continuously and exhibit better convergence properties. We address this gap through a game-theoretic approach, modelling the self-adaptive system and its environment as players in a stochastic multi-player game, and employing probabilistic model checking to synthesise adaptation strategies that optimise quality objectives under uncertainty.

\section{Probabilistic Model Checking of Stochastic Games for Stability-Aware Self-Adaptation}
\label{sec_model}
This section presents the formal foundation of the proposed stability-aware self-adaptation approach. The objective is to synthesise adaptation strategies that satisfy quality requirements consistently under runtime uncertainty. To achieve this, the self-adaptive system and its environment are modelled as a stochastic multi-player game (SMG), in which the system player synthesises optimal adaptation strategies with respect to multi-objective quality attributes, whilst the environment player captures adversarial, uncontrollable runtime disturbances. Architectural tactics constitute the actions available to the system, and their selection is governed by strategy synthesis against rPATL-specified adaptation goals, weighted to reflect the relative priority of quality attributes. Trade-offs between quality attributes are therefore managed as the mechanism through which adaptation goals are achieved. In addition to formal synthesis, the model tracks quality of adaptation metrics \cite{Villegas2011}---settling behaviour, adaptation frequency, and resource overshoot---to support empirical evaluation of the adaptation process.

\subsection{Problem formulation}
\label{sec_model_problem}
The core problem is ensuring that a self-adaptive system consistently satisfies the quality requirements under continuous runtime uncertainty. Sources of uncertainty include fluctuating workloads, operational disturbances, and the probabilistic outcomes of adaptation actions. As multiple quality requirements (such as response time and throughput) are simultaneously subject to this uncertainty, their trade-offs must be managed carefully to ensure that adaptation decisions consistently drive the system towards its adaptation goals. Managing these trade-offs is therefore treated as the mechanism through which quality requirements are satisfied, rather than as a goal in its own right. Given the probabilistic nature of both the environment and adaptation outcomes, the problem is modelled stochastically rather than deterministically.

The proposed approach builds upon the framework for modelling, analysing and automatic verification of turn-based stochastic multi-player games (SMGs) \cite{Chen2013b}. Stochastic games provide a natural means of modelling the self-adaptive system and its quality goals under uncertainty \cite{Chen2013b,Chen2013a}. Probabilistic model checking enables verification of quantitative properties in probabilistic temporal logic \cite{Chen2013a}. The PRISM-games tool, built on the code-base of the PRISM model checker, supports quantitative verification for SMGs, where games are specified using the PRISM modelling language \cite{Chen2013a}. In this tool, SMGs are described as a model composed of \textit{modules}, where their state is determined by a set of \textit{variables} and their behaviour is specified by a set of \textit{guarded commands}, containing an optional action label, a guard and a probabilistic update for the module variables \cite{Chen2013a}:
{\footnotesize
\[ [\mathtt{action}] \; \; \mathtt{guard} \; \; -> \; \; \mathtt{prob_1} \; : \; \mathtt{update_1} \; \; + \; \; \dots \; \; + \; \; \mathtt{prob_n} \; : \; \mathtt{update_n}  \]
}

Property specifications in PRISM-games are written using a probabilistic temporal logic with rewards called rPATL \cite{Chen2013a,Chen2013b}. rPATL is an extension of PATL \cite{Chen2007}, itself an extension of ATL \cite{Alur2002}, and supports quantitative specification of whether a coalition of players has a strategy ensuring that either the probability of an event's occurrence or an expected reward measure meets a given threshold \cite{Chen2013b}. It incorporates the coalition operator $ \langle\langle C \rangle \rangle $ of ATL \cite{Alur2002}, the probabilistic operator $ \mathsf{P}_{\bowtie q} $ of PCTL \cite{Bianco1995}, and the reward operator $ \mathsf{R}_{\bowtie x}^{r} $ from \cite{Forejt2011} for reasoning about reward and cost measures \cite{Chen2013a}. 

By expressing reward-based properties, rPATL enables reasoning about the maximum and minimum rewards that a player can achieve under different strategies. This supports the synthesis of adaptation strategies that optimise quality requirements and enables the selection of adaptation actions that satisfy quality requirements under uncertainty. In this work, the synthesis problem is realised using the long-run reward objectives supported by PRISM-games~2.0 \cite{Kwiatkowska2016}, as these are suited to reasoning about sustained operation and continuous satisfaction of quality requirements over time. The approach therefore consists of the SMG model (Section~\ref{sec_model_gameModel}) and the strategy synthesis procedure (Section~\ref{sec_model_strategy}), with the PRISM-games~2.0 implementation of the model detailed in Section~\ref{sec_implementation}.

\subsection{Stochastic Multi-Player Game Model}
\label{sec_model_gameModel}
We model the self-adaptive system and its environment as two players of an SMG, in which the system's objective is to satisfy quality requirements, that is, to reach a goal state that maximises the reward associated with quality attributes, whilst the environment acts as an opponent whose actions cannot be controlled. In each turn, only one player can choose between different strategies, and the outcome can be probabilistic. The system can choose between a set of adaptation actions, i.e. adaptation tactics, to achieve quality goals, while the environment is considered as an adversary to the system.

\begin{definition}{(SMG)}
\footnotesize
A \textit{turn-based stochastic multi-player game} (SMG) is a tuple $ \mathcal{G} = \langle \Pi, \mathnormal{S}, \mathnormal{A}, (\mathnormal{S_i})_{i \in \pi}, \Delta, \mathnormal{AP}, \mathcal{X}, \mathnormal{r} \rangle $, where $ \Pi $ is a finite set of players, $ \mathnormal{S} \neq \emptyset $ is a finite set of states, $ \mathnormal{A} \neq \emptyset $ is a finite set of actions, $ (\mathnormal{S_i})_{i \in \pi} $ is a partition of $ \mathnormal{S} $, $ \Delta : \mathnormal{S} \times \mathnormal{A} \rightarrow \mathcal{D}(\mathnormal{S}) $ is a partial transition function ($ \mathcal{D}(\mathnormal{S}) $ denotes the set of discrete probability distributions over the finite set $ \mathnormal{S} $), $ \mathnormal{AP} $ is a finite set of atomic propositions, $ \mathcal{X} : \mathnormal{S} \rightarrow 2^{\mathnormal{AP}} $ is a labeling function, and $ \mathnormal{r} : \mathnormal{S} \rightarrow \mathbb{R}_{\geq 0} $ is a reward structure mapping each state to a non-negative real-valued reward.
\end{definition}

In each state $ s \in \mathnormal{S} $, the set of available actions is denoted by $ \mathnormal{A}(s) = \{ a \in \mathnormal{A} \mid \Delta(s,a) \neq \bot \} $, assuming that $ \mathnormal{A}(s) \neq \emptyset $ for all states. The choice of action in each state $ s $ is under the control of one player $ i \in \Pi $, for which $ s \in \mathnormal{S}_i $.

The set of players is $\Pi = \{sys, env\}$, representing the self-adaptive system and its environment. The state space is partitioned into the states controlled by the system, $\mathnormal{S}_{sys}$, and the states controlled by the environment, $\mathnormal{S}_{env}$, such that $\mathnormal{S} = \mathnormal{S}_{sys} \cup \mathnormal{S}_{env}$ and $\mathnormal{S}_{sys} \cap \mathnormal{S}_{env} = \emptyset$. The set of actions is $\mathnormal{A} = \mathnormal{A}_{sys} \cup \mathnormal{A}_{env}$, where $\mathnormal{A}_{sys}$ and $\mathnormal{A}_{env}$ denote the actions available to the system and environment, respectively. The set $\mathnormal{AP}$ contains atomic propositions defined over the state variables, including a proposition \textit{goal} that is satisfied when the required quality objectives are achieved.

\begin{definition}{(Path)} 
\footnotesize
A \textit{path} of SMG $ \mathcal{G} $ is a possibly infinite sequence $ \lambda = s_0a_0s_1a_1 \dots $, such that $ a_j \in \mathnormal{A}(\mathnormal{s}_j) $ and $ \Delta (\mathnormal{s}_j,\mathnormal{a}_j)(\mathnormal{s}_{j+1}) > 0 $ for all $ j $. $ \Omega^+_{\mathcal{G}} $ denotes the set of finite paths in $ \mathcal{G} $.
\end{definition} 

$ r $ denotes the reward for labelling goal states with their associated utility. The reward of a state $ s $ is defined as $ r(s) = \sum_{i=1}^{q} u_i(v_i^s) $ if $ s \models $ (satisfies) \textit{goal}, where $ u_i \in [0,1] $  is the utility function for the quality goal $ i \in \{1,\dots,q\} $, and $ v_i^s $ is the value of the state variable associated with the architectural property representing quality attribute $ i $ in state $ s $.

\begin{definition}{(Reward structure)}
\footnotesize
A reward structure for $\mathcal{G}$ is a function $r : S \rightarrow \mathbb{R}_{\geq 0}$ assigning a non-negative real-valued reward to each state.
\end{definition}

The reward structure is used to quantify quality objectives for optimisation (maximisation or minimisation); assigning reward values to each state. 

\begin{definition}{(Strategy)} 
\footnotesize
A \textit{strategy} for player $ i \in \Pi $ in $ \mathcal{G} $ is a function $ \sigma_i : (\mathnormal{SA})*\mathnormal{S}_i \rightarrow \mathcal{D}(\mathnormal{A}) $ which, for each path $ \lambda . s \in \Omega^+_ \mathcal{G} $ where $ s \in \mathnormal{S}_i $, selects a probability distribution $ \sigma_i(\lambda . s) $ over $ \mathnormal{A}(s) $.
\end{definition}

A strategy $ \sigma_i $ is memoryless if $ \sigma_i(\lambda.s) = \sigma_i(\lambda'.s) $ for all paths $ \lambda.s, \lambda'.s \in \Omega^+_ \mathcal{G} $, and deterministic if $ \sigma_i(\lambda.s) $ is a Dirac distribution for all $ \lambda.s \in \Omega^+_ \mathcal{G} $.

\subsection{Strategy Synthesis}
\label{sec_model_strategy}
Strategy synthesis is based on the multi-objective long-run reward queries supported by PRISM-games~2.0 \cite{Kwiatkowska2016}. Unlike classical reachability-reward objectives, long-run reward queries allow reasoning about quality requirements over sustained operation, which is appropriate for self-adaptive systems expected to satisfy quality requirements continuously at runtime.

rPATL queries are used to check for the existence of a strategy that optimises an objective or satisfies a given probability or reward bound \cite{Chen2013a}. Model checking also supports optimal \textit{strategy synthesis} \cite{Chen2013a} for a given property. In our case, we use \textit{memoryless deterministic strategies}, which resolve choices in each state on the basis of the current state alone \cite{Chen2013a}. Such strategies are guaranteed to achieve the optimal expected rewards \cite{Chen2013a}.

We perform strategy synthesis using \textit{multi-objective queries} supported by PRISM-games~2.0, computing Pareto-optimal strategies with respect to multiple quality attributes. The synthesis objective is to identify adaptation strategies that satisfy quality requirements during sustained operation under adversarial workload conditions. Multi-objective queries are expressed as Boolean combinations of long-run reward-based adaptation goals with associated weights \cite{Kwiatkowska2016}. These weights reflect the relative priority of quality attributes, with quality of service attributes (e.g., response time) assigned higher weights as the primary targets of adaptation. The resulting synthesised strategy represents the optimal policy of the system player for tactic selection under uncertainty, formally guaranteeing that the weighted adaptation goals are satisfied in the long run.

For example, a multi-objective query for synthesising a strategy that satisfies long-run thresholds for response time and energy can be written as
{\footnotesize
\[
\langle\langle sys \rangle\rangle
\left(
R\{\texttt{"response\_time"}\}_{\leq v_1}[S]
\wedge
R\{\texttt{"energy"}\}_{\leq v_2}[S]
\right),
\]
}
where $v_1$ and $v_2$ denote the target thresholds for the corresponding quality attributes.

\section{PRISM-games Implementation of the Stability-Aware Self-Adaptation Model}
\label{sec_implementation}
This section describes the implementation of the formal model (presented in Section~\ref{sec_model}) using PRISM-games~2.0 \cite{Chen2013a,Kwiatkowska2016}. The state space and behaviour of the game are generated from stochastic processes under the control of the two players---the self-adaptive system and its environment---whose modules, variables, and guarded commands are specified in the PRISM modelling language. The implementation covers the players and turn structure (Section~\ref{sec_implementation_players}), the environment and system modules (Section~\ref{sec_implementation_environment} and~\ref{sec_implementation_system}), and the properties and reward structures used for strategy synthesis (Section~\ref{sec_implementation_rewards}). The complete PRISM-games encodings and generic command patterns are provided in Appendix~\ref{appendix_prism}.

\subsection{Players and Turn Structure}
\label{sec_implementation_players}
\paragraph{Players definition.}
The PRISM-games encoding of the stochastic game players is provided in Listing~\ref{code_players} in Appendix~\ref{appendix_prism}. It defines player $ \mathsf{env} $, which controls the actions that the system environment can take, and player $ \mathsf{sys} $, which controls the actions taken by the adaptation controller and the execution of adaptation tactics. The global variable $ \mathsf{t} $ is used to alternate turns between the system and the environment.

\paragraph{The self-adaptive system (player \textit{sys})}
controls the process that models the adaptation controller of the self-adaptive system, which is responsible for triggering and executing adaptation actions. The set of actions available to the system $A_{sys}$ is the set of adaptation tactics defined in the adaptation controller (e.g., horizontal scaling, vertical scaling, and increasing VM capacity). The generic command pattern for actions $a \in A_{sys}$ is provided in Appendix~\ref{appendix_prism}. In this pattern, $\mathtt{C_a}$ denotes the constraint for executing tactic $\mathtt{a}$ (e.g., sufficient capacity of a physical machine (PM) to accommodate virtual machines (VMs)); $\neg \mathtt{goal}$ prevents expanding the state space beyond the satisfaction of the adaptation goal; and $\mathtt{t} = \mathnormal{sys}$ constrains execution to states controlled by the system player, that is, states $s \in S_{sys}$. The command includes the possible updates $\mathtt{update_a^i}$, corresponding to the probabilistic outcome of executing $\mathtt{a}$, together with their associated probabilities $\mathtt{prob_a^i}$, and returns the turn to the environment player through the control variable $\mathtt{t'}$.

\paragraph{The environment (player \textit{env})} 
controls the process that models potential disturbances to system quality that are outside the system's control (e.g., VM failure, server fault, network latency). The environment process is specified as a set of commands with asynchronous actions $a \in A_{env}$, and its local choices are specified non-deterministically to obtain a rich specification of the environment's behaviour. The generic command pattern for environment actions is provided in Appendix~\ref{appendix_prism}. In this pattern, $\mathtt{C_a^e}$ denotes the environment constraints for executing action $\mathtt{a}$; $\neg \mathtt{end}$ prevents the generation of further states once an absorbing state has been reached; and $\mathtt{t} = \mathnormal{env}$ constrains execution to states controlled by the environment player, that is, states $s \in S_{env}$. The command includes the possible updates $\mathtt{update_a^i}$, corresponding to probabilistic outcomes of executing $\mathtt{a}$, along with their associated probabilities $\mathtt{prob_a^i}$, and returns the turn to the system player through the update of the turn variable $\mathtt{t'}$.

\subsection{Environment Module}
\label{sec_implementation_environment}
The \textsf{environment} module (encoding shown in Listing~\ref{code_environment}) provides a representative specification of the system's environment, introducing disturbance to system quality through variables representing configurations that affect QoS provision, e.g. changes in the number of VMs and PMs. These behaviours are parametrised by the constants: {\footnotesize \textsf{MAX\textunderscore TOTAL\textunderscore VM\textunderscore NUM}} and {\footnotesize \textsf{MAX\textunderscore TOTAL\textunderscore PM\textunderscore NUM}}, which constrain the maximum number of VMs and PMs respectively that the environment can use to introduce disturbance; {\footnotesize \textsf{MAX\textunderscore TOTAL\textunderscore VM\textunderscore CAP}} and {\footnotesize \textsf{MAX\textunderscore TOTAL\textunderscore PM\textunderscore CAP}}, constrain the maximum capacity of VMs and PMs respectively; {\footnotesize \textsf{MAX\textunderscore VM\textunderscore CHANGE}}, the maximum number of virtual machines (VMs) that the environment can change to interrupt system execution; and {\footnotesize \textsf{MAX\textunderscore PM\textunderscore CHANGE}}, the maximum number of physical machines (PMs) that the environment can change to introduce disturbance to QoS provision (e.g., response time). For simplicity, we assume that all PMs and VMs have the same capacity.

The current state of the environment is defined using the variables \textsf{current\textunderscore vm\textunderscore num} and \textsf{current\textunderscore pm\textunderscore num}, corresponding to the changes introduced by the environment at the current turn with respect to the number of VMs and PMs respectively, and \textsf{total\textunderscore vm\textunderscore cap} and \textsf{total\textunderscore pm\textunderscore cap}, which keep track of the total capacity of VMs and PMs respectively.

At each turn, the environment action sets the disturbance variables (changing system configurations) using the command in Listing~\ref{code_environment} line 12. The guard checks that: (i) it is the turn of the environment ({\footnotesize \textsf{t=TURN\textunderscore ENV}}); (ii) an absorbing state has not been reached yet (\textsf{!end}); and (iii) the total number of VMs and PMs, as well as their total capacities, will not exceed the maximum specified for all types of disturbance. If these conditions are satisfied, the command: (i) sets the current configuration variables (e.g. $d_{vm}$); (ii) updates the total capacity variables with the current disturbance variables; and (iii) gives the turn to the system ({\footnotesize \textsf{t'=TURN\textunderscore SYS}}).

\subsection{System Module}
\label{sec_implementation_system}
The \textsf{system} module models the behaviour of the system, including the adaptation controller and the execution of adaptation tactics (Listing~\ref{code_system}). This module is parameterised by the following constants: (i) {\footnotesize \textsf{MIN\_PM\_NUM}} and {\footnotesize \textsf{MAX\_PM\_NUM}}, which specify the minimum and maximum number of PMs; (ii) {\footnotesize \textsf{MIN\_VM\_NUM}} and {\footnotesize \textsf{MAX\_VM\_NUM}}, specify the minimum and maximum number of VMs that PMs can accommodate; (iii) {\footnotesize \textsf{MIN\_PM\_CAP}} and {\footnotesize \textsf{MAX\_PM\_CAP}}, specify the minimum and maximum computational capacity of a PM configuration; (iv) {\footnotesize \textsf{MIN\_VM\_CAP}} and {\footnotesize \textsf{MAX\_VM\_CAP}}, specify the minimum and maximum computational capacity of a VM configuration; (v) {\footnotesize \textsf{STEP\_NUM}} and {\footnotesize \textsf{STEP\_CAP}}, are used to increase or decrease the configuration; and (vi) {\footnotesize \textsf{INIT\_PM\_NUM}}, {\footnotesize\textsf{INIT\_VM\_NUM}}, {\footnotesize\textsf{INIT\_VM\_CAP}}, and {\footnotesize\textsf{INIT\_PM\_CAP}}, specify the initial configuration of the architecture with respect to PMs, VMs, and VM capacity.

The variables of the module represent: the current configuration of the architecture (\textsf{pm\textunderscore num}, \textsf{vm\textunderscore num}, \textsf{pm\textunderscore cap}, \textsf{vm\textunderscore cap}); the currently provisioned quality of service (\textsf{response\textunderscore time}, \textsf{energy}, \textsf{cost}), which forms the target of rPATL-based strategy synthesis for satisfying quality requirements; and quality of adaptation metrics \cite{Villegas2011} (\textsf{settling\textunderscore time}, \textsf{resource\textunderscore overshoot}, \textsf{adaptation\textunderscore frequency}), which are tracked within the model state to support empirical evaluation of the quality of the adaptation process. These metrics are not targets of formal synthesis; rather, their values are recorded across simulation runs and analysed as part of the empirical validation.

\subsection{Properties and Rewards}
\label{sec_implementation_rewards}
To synthesise adaptation strategies that satisfy quality requirements, we use rPATL to specify quality properties. These are provided as input to PRISM-games, which synthesises optimal adaptation actions for the corresponding quality objectives. We employ \textit{long-run} properties supported by PRISM-games~2.0 \cite{Kwiatkowska2016}, which enable the specification of properties for autonomous systems operating over extended periods and allow measures such as energy consumption per time unit to be expressed \cite{Kwiatkowska2016}.

The effect of adaptation strategies on quality requirements is encoded using reward structures that assign real values to quality objectives \cite{Kwiatkowska2016}. Long-run average rewards are used to express quality objectives over sustained operation. Each objective is associated with a \textit{target} value $v$, representing either a maximum or a minimum reward threshold. In PRISM-games~2.0, a long-run reward objective for reward structure \texttt{"r"} is written as $R\{\texttt{"r"}\}_{\geq v}[S]$, where $[S]$ denotes a long-run reward property. Multi-objective queries are expressed as Boolean combinations of such reward objectives \cite{Kwiatkowska2016}. 

\section{Experimental Evaluation}
\label{sec_experiments}
This section reports the experimental evaluation of the stability-aware self-adaptation approach. The evaluation is structured around two tiers, corresponding to the two interdependent dimensions of architectural stability (defined in Section~\ref{sec_background}): QoS provision by the managed system, and quality of adaptation by the managing system \cite{Salama2019}. The former assesses whether the synthesised strategies satisfy the quality requirements under adversarial workload conditions. The latter assesses whether the approach improves quality of adaptation compared with baseline self-adaptation, measured using the adaptation metrics \cite{Villegas2011}.

\subsection{Experimental Setup}
\label{sec_experiments_setup}
\paragraph{Implementation and Baseline.}
A prototype of the cloud self-adaptive architecture was implemented using Java JDK~1.8 and executed on a machine with an Intel Core i5 2.9\,GHz processor and 16\,GB RAM. The prototype realises a foundational self-adaptation controller \cite{Salehie2009}---referred to hereafter as the \textit{baseline}---comprising four components: \textit{Monitor}, \textit{Detector}, \textit{Adaptation Engine}, and \textit{Adaptation Executor}. The stability-aware approach extends this controller with game-theoretic strategy synthesis: strategies synthesised in PRISM-games~2.0 are exported to the prototype and guide the Adaptation Engine in tactic selection based on long-run reward under adversarial workload conditions.

\paragraph{Benchmarks.}
The experiments used the \textit{RUBiS} benchmark \cite{rubis}, an online auction application comprising two workload patterns: browsing, covering read-only services, and bidding, simulating read- and write-intensive services. RUBiS services were mapped to Million Instructions Per Second (MIPS) ratings and organised into five service request types (see Table~\ref{tbl_experimentsServiceTypes} in Appendix~\ref{appendix_benchmarks}): S\#1 (browsing only), S\#2 (bidding only), and S\#3--S\#5 (mixed compositions of the two patterns at varying proportions). Request volume was varied proportionally according to the \textit{World Cup 1998} trend \cite{WorldCup98}, which exhibits sustained low demand in the early phase followed by sharp volatility from day~40 onwards, with peak request volumes exceeding 70{,}000 per day (see Figure~\ref{graph_workload_worldcup98} in Appendix~\ref{appendix_benchmarks}). The trend was compressed so that one day (86400 seconds) corresponds to 864 seconds of experiment time and was applied separately for each service type.

\paragraph{Testbed Configuration.}
The initial deployment comprised 10 IBM x3550 hosts, each configured with 2~$\times$~Xeon X5675 3067\,MHz (6 cores, 256\,GB RAM). CPU frequencies were mapped to MIPS ratings of 3067 MIPS per core \cite{Beloglazov2012}, with energy consumption calculated using the power models of \cite{Beloglazov2012}. The maximum architecture capacity is 1000 hosts. Virtual Machine (VM) characteristics correspond to the General Purpose Amazon EC2 instance family \cite{AmazonEC2}; three instance types were used: \textsf{m4.large} (2~vCPU at 2.4\,GHz, 8\,GB RAM), \textsf{m4.xlarge} (4~vCPU at 2.4\,GHz, 16\,GB RAM), and \textsf{m4.2xlarge} (8~vCPU at 2.4\,GHz, 32\,GB RAM), with operational costs of 0.1, 0.2, and 0.4~\$/hour respectively. The initial deployment comprised 15 VMs (5 of each type), allocated according to declared resource requirements, with dynamic consolidation applied under runtime workload.


\paragraph{Quality Requirements and Adaptation Metrics.}
The quality requirements evaluated in both approaches are, in order of priority: (i) \textit{performance}, measured by response time (milliseconds from request submission to response delivery); (ii) \textit{greenability} \cite{Lago2015,Calero2015}, measured by energy consumption of running hosts (kWh); and (iii) \textit{operational cost}, defined by the cost of computational resources of running VMs. These requirements are potentially contradictory: improving response time may require provisioning additional resources, thereby increasing energy consumption and operational cost. These constitute the quality requirements---and adaptation goals---assessed in the first evaluation tier. In the stability-aware approach, they are the targets of rPATL synthesis in PRISM-games, with response time assigned the highest weight, and trade-offs between them are managed through multi-objective strategy synthesis. In the baseline, they are the triggers for reactive tactic selection without explicit trade-off reasoning.

Quality of adaptation is assessed empirically using the metrics of \cite{Villegas2011}: (i) \textit{adaptation frequency}, number of adaptation actions performed; (ii) \textit{adaptation overhead}, time spent per adaptation event; (iii) \textit{resource overshoot}, computational resources consumed in the adaptation process; and (iv) \textit{settling behaviour}, assessed through the response time satisfaction rate (the percentage of service requests whose response time satisfied the requirement). 

\paragraph{Adaptation Tactics.}
The adaptation tactics available to both approaches follow the taxonomy of \cite{Bass2012} and include: horizontal and vertical scaling of hosts and VMs, VM consolidation for energy savings, concurrency via multi-threading, and dynamic priority scheduling. Tactics are associated with quality attributes by priority: dynamic scheduling, concurrency, vertical scaling, and horizontal scaling address response time in that order; VM consolidation, vertical de-scaling, and horizontal de-scaling address energy consumption and operational cost. Both approaches draw on the same tactics catalogue; the distinction lies in how the Adaptation Engine selects among them.

\subsection{QoS Results}
\label{sec_experiments_resultsQoS}
\begin{figure}[!h]
\centering
\includegraphics[width=\textwidth]{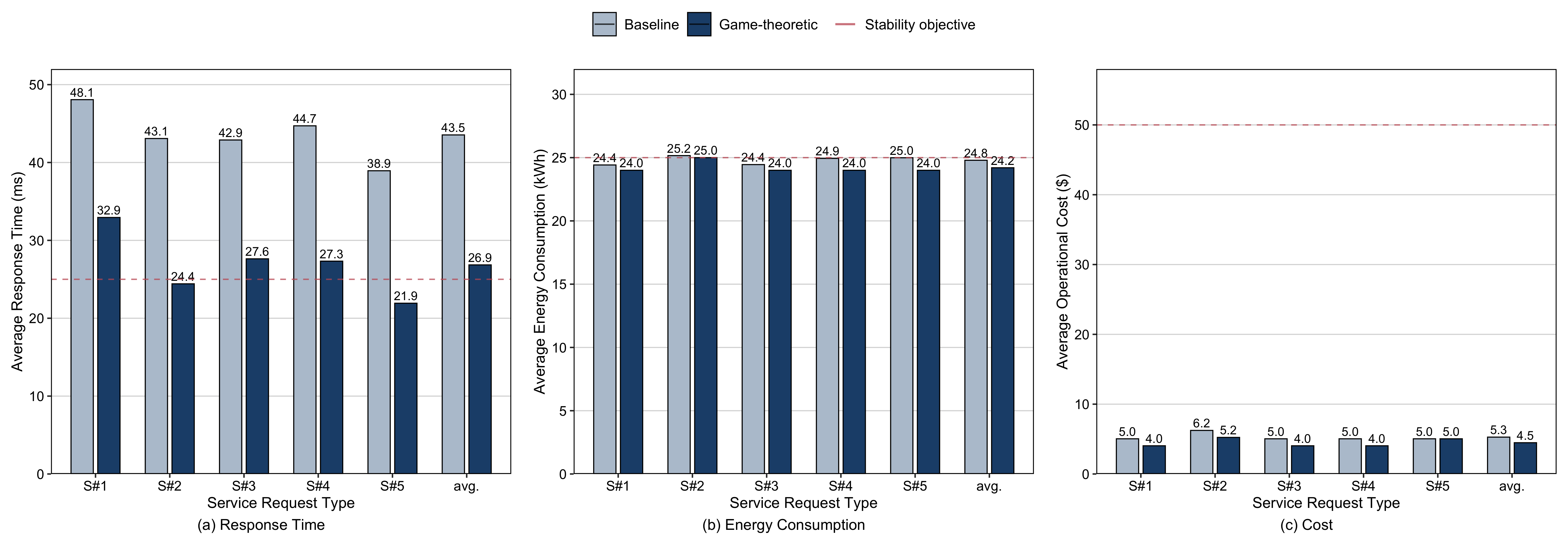}
\caption{Average QoS results}
\label{graph_average_stabilityAttributes}
\end{figure}

Figure~\ref{graph_average_stabilityAttributes} reports the average response time, energy consumption, and operational cost for each service type, with the stability objective shown as a dashed line in each panel. The stability-aware approach satisfied the response time requirement across all service types, achieving an average of 26.9\,ms against the 25\,ms stability objective, compared with 43.5\,ms for the baseline. Both approaches satisfied the energy consumption requirement, with the stability-aware approach consuming an average of 24.2\,kWh compared with 24.8\,kWh for the baseline. Operational cost was satisfied by the stability-aware approach (average 4.5~\$) and marginally exceeded by the baseline (average 5.3~\$) relative to the 50~\$ objective.

\vspace{-10pt}

\begin{figure}[!h]
\centering
\includegraphics[width=0.65\textwidth]{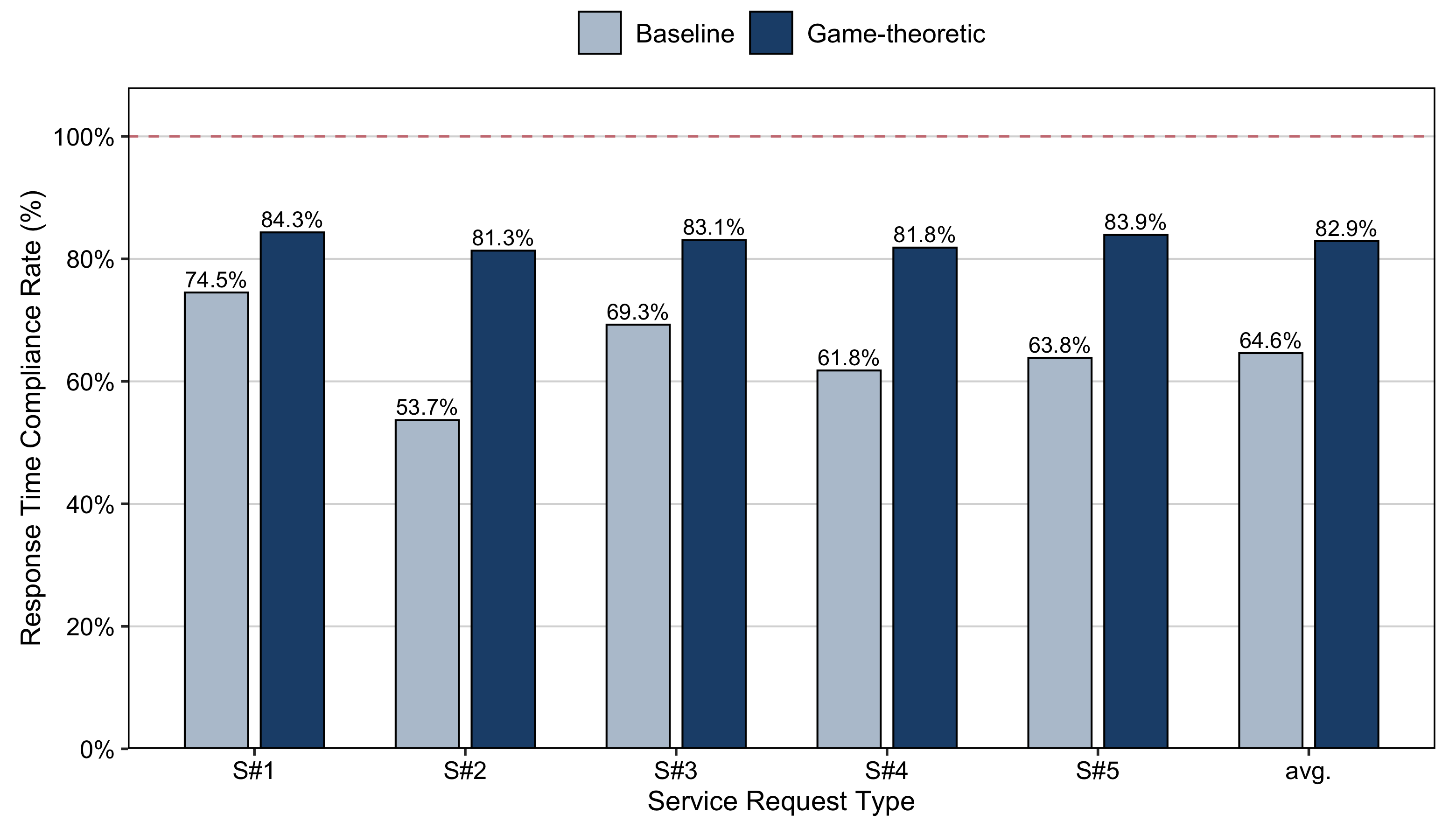}
\caption{Average response time satisfaction rate}
\label{graph_serviceRequests_responseTime_averageSatisfaction}
\end{figure}

Figure~\ref{graph_serviceRequests_responseTime_averageSatisfaction} reports the percentage of service requests whose response time satisfied the requirement for each service type, revealing that the stability-aware approach achieved a satisfaction rate of 82.9\% on average, compared with 64.6\% for the baseline. A higher satisfaction rate---not merely lower average response time---is the relevant indicator of stability achievement for the managed system, showing that the synthesised strategies maintain quality requirement satisfaction consistently across the workload trend, including peak periods.

\vspace{-10pt}

\begin{figure}[!h]
\centering
\includegraphics[width=\textwidth]{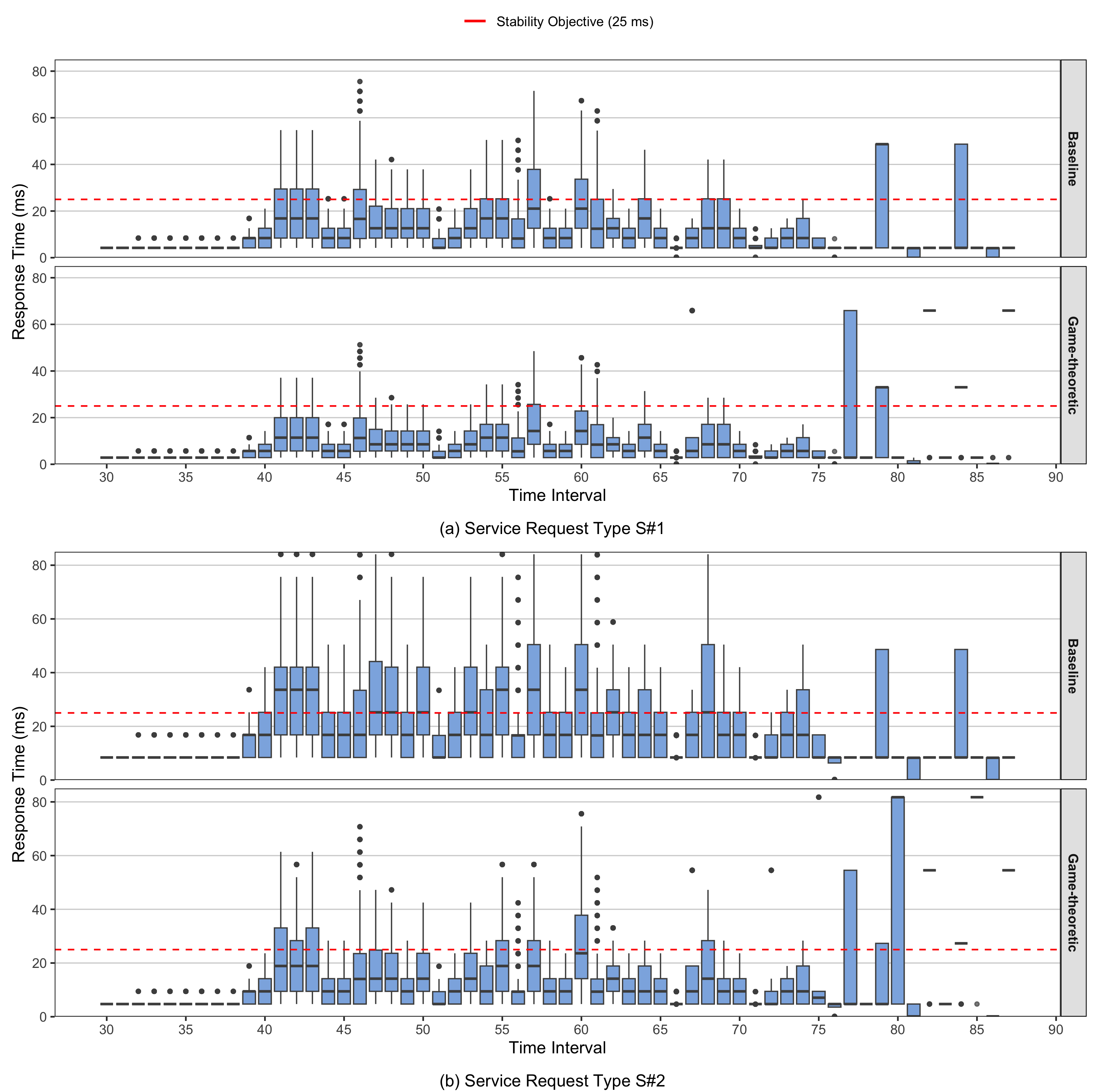}
\caption{Response time distribution across peak workload intervals}
\label{graph_serviceRequests_responseTime_S0S1_boxplot}
\end{figure}

The distribution of response times across peak workload intervals is shown in Figure~\ref{graph_serviceRequests_responseTime_S0S1_boxplot} for service types S\#1 and S\#2, representing the browsing and bidding workload patterns of the RUBiS benchmark. The figure confirms that the stability-aware approach maintains tighter and more consistently bounded distributions around the stability objective during the high-volatility phase of the workload trend across both patterns.

These results confirm that the stability-aware approach synthesises strategies that satisfy all three quality requirements under adversarial workload conditions, and sustains that satisfaction more consistently than baseline self-adaptation across the full workload trend.

\subsection{Quality-of-Adaptation Results}
\label{sec_experiments_resultsAdaptation}
\begin{figure}[!h]
\centering
\includegraphics[width=0.85\textwidth]{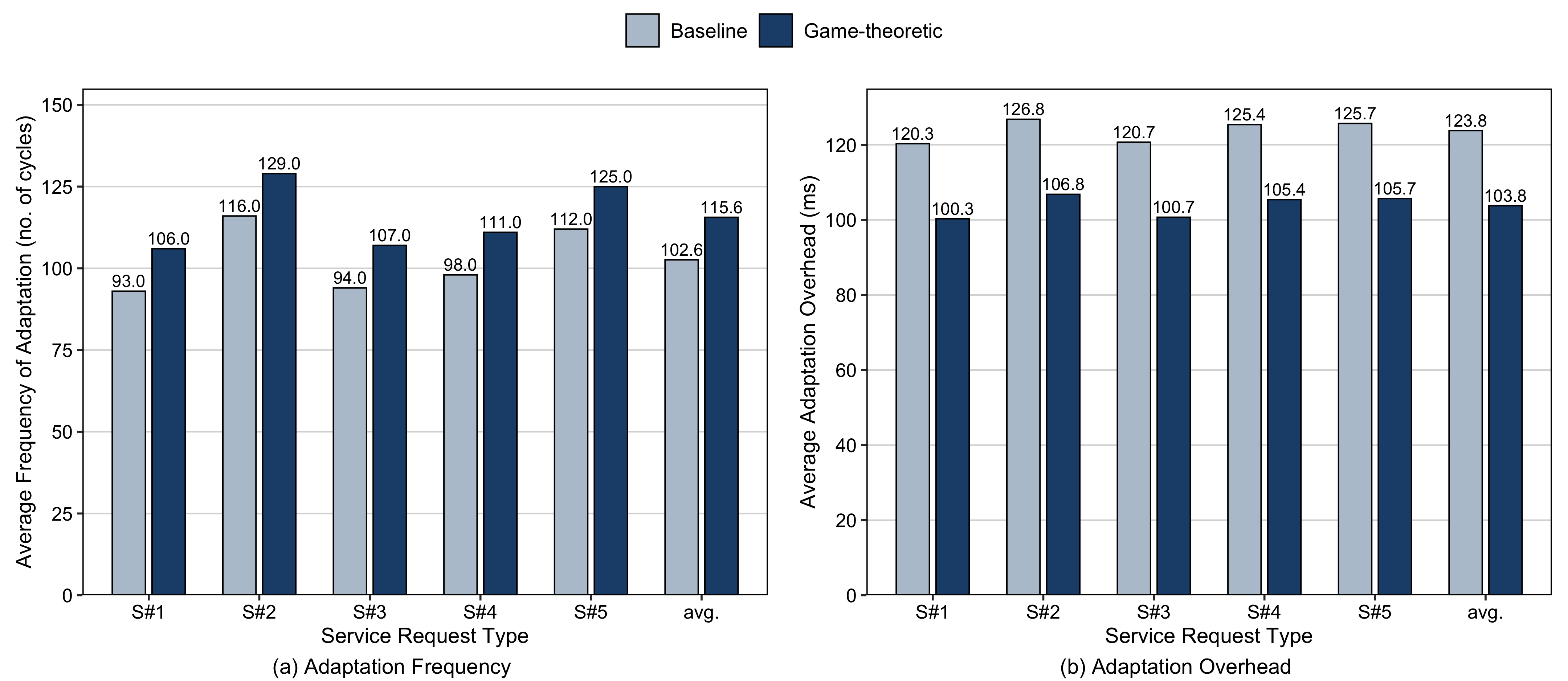}
\caption{Average adaptation frequency and overhead.}
\label{graph_average_adaptationProperties}
\end{figure}

This subsection reports the quality of adaptation results measured against the adaptation metrics of \cite{Villegas2011}. Figure~\ref{graph_average_adaptationProperties} reports adaptation frequency and adaptation overhead for each service type.

\paragraph{Adaptation Frequency.}
The stability-aware approach performs more adaptation actions on average (115.6 vs 102.6), reflecting greater responsiveness to workload volatility during the adversarial phase of the workload trend. Rather than waiting for sustained violations before acting, the synthesised strategies trigger adaptation more readily in response to adversarial workload conditions, enabling earlier corrective action and contributing to the higher response time satisfaction rate observed in the QoS results.

\paragraph{Adaptation Overhead.}
Despite performing more adaptation actions, the stability-aware approach incurs lower overhead (103.8\,ms vs 123.8\,ms on average). The baseline incurs higher cost because it does not maintain a pre-synthesised strategy, whereas the stability-aware approach commits to adaptation actions guided by the synthesised strategy, reducing the per-event reasoning cost. The lower overhead suggests that the increase in adaptation frequency does not translate into a disproportionate processing cost.

\paragraph{Resource Overshoot.}
The QoS results establish that the stability-aware approach maintains lower average resource consumption across all service types --- 24.2\,kWh energy and 4.5~\$ operational cost, compared with 24.8\,kWh and 5.3~\$ for the baseline. This reduction in resource overshoot during adaptation is consistent with the lower adaptation overhead: each adaptation action is more precisely targeted, provisioning resources in response to anticipated workload conditions rather than reacting to observed violations with excessive re-provisioning.

\paragraph{Settling Behaviour.}
The response time satisfaction rate (82.9\% vs 64.6\%) provides the primary evidence of settling behaviour. A higher satisfaction rate indicates that following each adaptation action, the system returns to and maintains quality requirement satisfaction more consistently, with fewer intervals in which violations recur before the next adaptation action. The response time distributions during peak workload intervals (Figure~\ref{graph_serviceRequests_responseTime_S0S1_boxplot}) corroborate this, showing tighter distributions with fewer extreme outliers above the stability objective under high adversarial workload conditions.

These results confirm that the stability-aware approach improves quality of adaptation across all four metrics of \cite{Villegas2011}: lower adaptation overhead, lower resource overshoot, higher response time satisfaction rate as an indicator of settling behaviour, and greater responsiveness through higher adaptation frequency.

\subsection{Discussion}
\label{sec_experiments_discussion}
The results across both evaluation tiers confirm the stability contribution of the proposed approach. The synthesised strategies satisfy all three quality requirements simultaneously under adversarial workload conditions, with a response time satisfaction rate of 82.9\% compared with 64.6\% for the baseline. This is achieved despite the potentially contradictory nature of the quality requirements: improving response time requires provisioning additional resources, which in turn exerts pressure on energy consumption and operational cost. The results confirm that trade-offs between these requirements are successfully managed through multi-objective strategy synthesis, demonstrating the effectiveness of rPATL multi-objective synthesis over long-run rewards as a mechanism for achieving the managed system dimension of architectural stability.

The stability-aware approach improves the quality of adaptation across the four metrics of \cite{Villegas2011}. Adaptation overhead is lower, resource overshoot is reduced, and settling behaviour is more consistent despite higher adaptation frequency. This confirms the empirical dimension of the stability contribution: the managing system exhibits more stable adaptation behaviour under the synthesised strategies than under reactive baseline self-adaptation.

The results further reveal a mutually reinforcing relationship between the two tiers. The same mechanism---committing to strategies synthesised over long-run rewards under adversarial conditions---simultaneously improves QoS satisfaction and adaptation process behaviour. Higher adaptation frequency is not a cost of the approach; it is the mechanism through which earlier corrective action is taken, enabling the system to sustain quality requirement satisfaction across a greater percentage of service requests. Lower adaptation overhead and reduced resource overshoot follow from the precision of the synthesised strategy, which avoids the excessive re-evaluation and re-provisioning characteristic of reactive adaptation. The two dimensions of architectural stability---the managed system and the managing system---are therefore jointly achieved, not traded off.

\vspace{-10pt}
\paragraph{Threats to Validity.}
The main threats to validity concern the experimental baseline, the scope of the benchmark and workload setting, as well as the operationalisation of adaptation-process metrics. In terms of \textit{internal validity}, the comparison is conducted against a single baseline implementation; variation in the baseline implementation could affect the relative results. The prototype was executed on a fixed hardware configuration, and performance characteristics may differ across infrastructure. For \textit{external validity}, the evaluation uses a single benchmark application (RUBiS) under a single workload trend (World Cup 1998); generalisation to other application domains or workload distributions requires further empirical validation, and the quality requirements and adaptation tactics considered are representative but not exhaustive. Regarding \textit{construct validity}, quality of adaptation is assessed using the metrics of \cite{Villegas2011}; settling behaviour is assessed through response time satisfaction rate. Directly measured settling time was not independently instrumented in the prototype, and direct settling time measurement is identified as a direction for future instrumentation.

\section{Related Work}
\label{sec_relatedWork}

\subsection{Trade-off Management for Self-Adaptive Architectures}
\label{sec_relatedWork_tradeoffs}
Managing trade-offs between quality attributes has been widely studied in software architecture. Seminal design-time approaches include the Architecture Tradeoff Analysis Method (ATAM) \cite{Kazman1998}, the Cost Benefit Analysis Method (CBAM) \cite{Nord2003}, PerOpteryx \cite{Koziolek2011b}, and quality-attribute-based economic valuation of architectural patterns \cite{Ozkaya2007}. Whilst these approaches have matured considerably, they address trade-offs as a design-time concern and do not transfer directly to the runtime management of quality attributes in self-adaptive systems.

At runtime, self-adaptive architectures must continuously satisfy quality requirements in the face of changing workloads and uncertain operating conditions \cite{Villegas2011}. Several approaches have considered runtime trade-off management \cite{Teich2009,Mirandola2010,Peng2012,Shen2012}. A systematic review \cite{Salama2017a} found that existing approaches treat trade-off management as a solution acting on individual quality attributes without addressing the fundamental adaptation properties that govern the quality of adaptation. In particular, the stability metrics (introduced in Section~\ref{sec_background})---settling time, resource overshoot, and frequency of adaptations---are not explicitly considered as objectives in the adaptation decision process \cite{Salama2017a}. Cheng et al. \cite{Cheng2012} presented a language for expressing adaptation strategies whilst considering multiple QoS objectives and uncertainties in adaptation outcomes; however, this approach is intended for human operators rather than autonomous runtime use. The present work addresses this gap by integrating stability awareness directly into the adaptation decision process, treating trade-off management as the mechanism through which architectural stability is pursued.

\subsection{Probabilistic Model Checking and Stochastic Games for Self-Adaptation}
\label{sec_relatedWork_games}
Probabilistic model checking has been established as a principled approach for providing quantitative assurances about the behaviour of self-adaptive systems at runtime. Calinescu et al. \cite{Calinescu2012} and Filieri et al. \cite{Filieri2011,Filieri2012} established the foundations for runtime quantitative verification and continuous assurance of non-functional requirements, but do not address multi-objective trade-off management or the quality of adaptation.

Camara et al. \cite{Camara2014c,Camara2015} employed stochastic games for proactive adaptation to balance the cost and benefits of proactive versus reactive adaptation strategies. Whilst this work represents the closest prior approach to ours in its use of the game-theoretic formalism, its objective and scope differ substantially from the present work. Their focus is proactive adaptation cost-benefit reasoning, whereas our focus is stability-aware self-adaptation through tradeoff management of QoS provision and quality of adaptation. This work uses rPATL multi-objective queries with long-run rewards to reason about competing quality objectives under uncertainty, models the environment as an adversarial player to capture runtime uncertainty, and evaluates adaptation behaviour through established stability metrics \cite{Villegas2011,Salama2019}.

\section{Conclusion and Future Work}
\label{sec_conclusion}
This paper presented a stability-aware architecture-based self-adaptation approach using probabilistic model checking of stochastic multi-player games to manage the two interdependent dimensions of architectural stability: QoS provision by the managed system, formally addressed through rPATL synthesis in PRISM-games~2.0, and quality of adaptation by the managing system, empirically addressed using adaptation metrics. The experimental evaluation showed that the synthesised strategies satisfied quality requirements under adversarial workload conditions, whilst improving quality of adaptation. Future work includes extending the evaluation to other application domains and workload distributions, per-event settling time measurement, and investigating whether strategy synthesis can moderate adaptation frequency.

\begin{credits}
\subsubsection{\ackname} 
This study was funded by X (grant number Y).

\subsubsection{\discintname}
The authors have no competing interests to declare that are relevant to the content of this article. 
\end{credits}

\appendix
\section{Experimental Benchmark and Workload}
\label{appendix_benchmarks}
Table~\ref{tbl_experimentsServiceTypes} lists the service request types used in the experimental evaluation and their corresponding MIPS mappings for the RUBiS workload patterns.
 
\begin{table}[!h]
\caption{Types of service requests used in the experimental evaluation}
\label{tbl_experimentsServiceTypes}
\centering
\scriptsize
\begin{tabularx}{0.95\textwidth}{
    >{\raggedright\arraybackslash}p{0.28\textwidth}
    >{\centering\arraybackslash}p{0.08\textwidth}
    >{\raggedright\arraybackslash}p{0.34\textwidth}
    >{\raggedright\arraybackslash}p{0.22\textwidth}
}
\toprule
\textbf{Service Pattern} &
\textbf{S\#} &
\textbf{Service Type} &
\textbf{Required MIPS}
\\
\midrule
browsing only &
1 &
read-only &
10,000
\\
\hline
bidding only &
2 &
read and write &
20,000
\\
\hline
\multirow{3}{=}{mixed with adjustable composition of the two service patterns} &
3 &
70\% browsing, 30\% bidding &
12,000
\\
&
4 &
50\% browsing, 50\% bidding &
15,000
\\
&
5 &
30\% browsing, 70\% bidding &
17,000
\\
\bottomrule
\end{tabularx}
\end{table}

\begin{figure}[!h]
\centering
\includegraphics[width=0.95\textwidth]{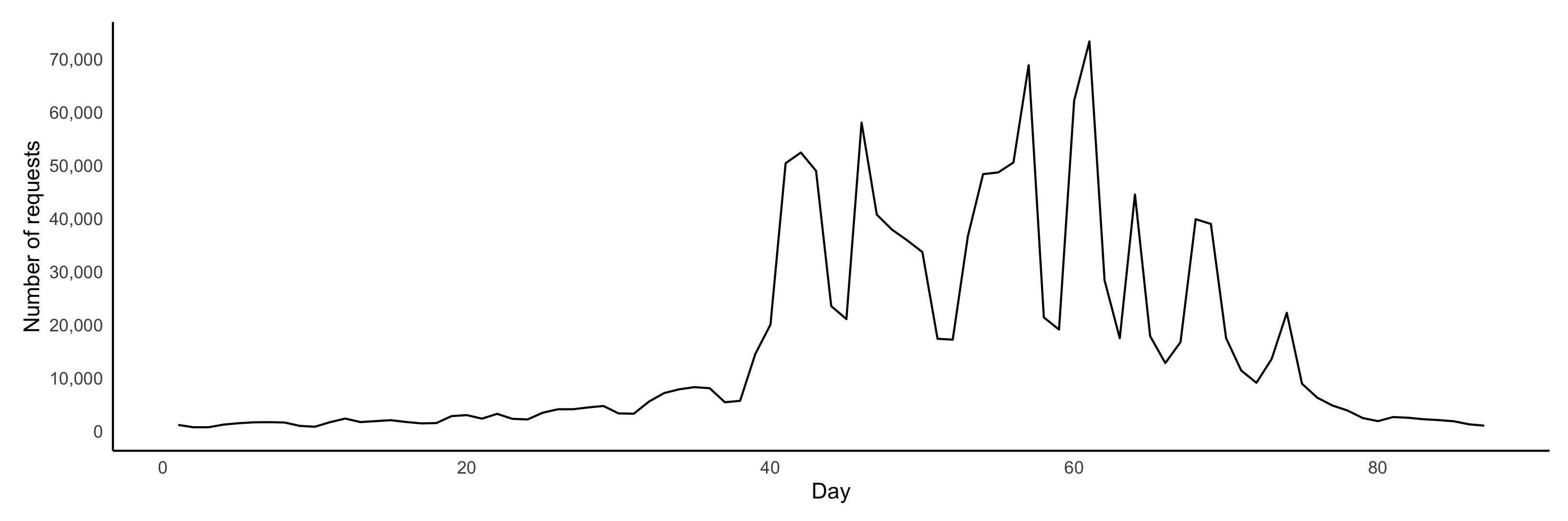}
\caption{World Cup 1998 workload trend.}
\label{graph_workload_worldcup98}
\end{figure}

Figure~\ref{graph_workload_worldcup98} illustrates the World Cup 1998 workload trend \cite{WorldCup98} used in the experiments, showing a prolonged low-demand phase followed by a highly volatile period with pronounced peaks in request volume.

\section{PRISM-games Implementation Details}
\label{appendix_prism}
This appendix provides the complete PRISM-games encodings corresponding to the implementation described in Section~\ref{sec_implementation}. It includes the players and turn structure (Listing~\ref{code_players}), the generic command patterns for the system and environment players, the \textsf{environment} module (Listing~\ref{code_environment}), and the \textsf{system} module (Listing~\ref{code_system}).

\paragraph{Players and turn structure.}
Listing~\ref{code_players} defines the stochastic game players and the turn variable used to alternate control between the self-adaptive system and the environment.

\begin{lstlisting}[frame=tb, caption={Players definition in PRISM-games 2.0}, label=code_players]
player env environment [] endplayer
player sys system [increase_pm_num], [decrease_pm_num],  [increase_vm_num], [decrease_vm_num], [increase_vm_cap], [decrease_vm_cap] endplayer
const TURN_SYS, TURN_ENV;
global t:[TURN_SYS..TURN_ENV] init TURN_ENV;
\end{lstlisting}

\paragraph{Generic command pattern for the system player.}
Each action $a \in A_{sys}$ available to the self-adaptive system follows the generic command pattern:
{\footnotesize
\begin{multline}
[\mathtt{a}] \; \; \mathtt{C_a} \wedge \neg \mathtt{goal} \wedge \mathtt{t} = \mathnormal{sys} \; \; -> \; \; \mathtt{prob_a^1} \; : \;
\\
\mathtt{update_a^1}\wedge \mathtt{t'} = \mathnormal{env} \; \; + \; \; \dots \; \; + \; \; \mathtt{prob_a^n} \; : \; \mathtt{update_a^n}\wedge \mathtt{t'} = \mathnormal{env}
\end{multline}
}

\paragraph{Generic command pattern for the environment player.}
Each action $a \in A_{env}$ available to the environment follows the generic command pattern:
{\footnotesize
\begin{multline}
[\mathtt{a}] \; \; \mathtt{C_a^e} \wedge \neg \mathtt{end} \wedge \mathtt{t} = \mathnormal{env} \; \; -> \; \; \mathtt{prob_a^1} \; : \;
\\
\mathtt{update_a^1}\wedge \mathtt{t'} = \mathnormal{sys} \; \; + \; \; \dots \; \; + \; \; \mathtt{prob_a^n} \; : \; \mathtt{update_a^n}\wedge \mathtt{t'} = \mathnormal{sys}
\end{multline}
}

\paragraph{Environment module.}
Listing~\ref{code_environment} shows the PRISM-games encoding of the \textsf{environment} module.

\begin{lstlisting}[frame=tb, caption={Environment module}, label=code_environment]
const MAX_VM_CHANGE, MAX_PM_CHANGE;
const MAX_TOTAL_VM_NUM, MAX_TOTAL_PM_NUM, 
        MAX_TOTAL_VM_CAP, MAX_TOTAL_PM_CAP;

module environment
current_vm_num: [1..MAX_TOTAL_VM_NUM] init 1;
current_pm_num: [1..MAX_TOTAL_PM_NUM] init 1;
total_vm_cap: [1..MAX_TOTAL_VM_CAP] init 1;
total_pm_cap: [1..MAX_TOTAL_PM_CAP] init 1;
[] (t=TURN_ENV)&(!end)& 
    ($d_{vm}$<MAX_VM_CHANGE)&
    ($d_{pm}$<MAX_PM_CHANGE)&
    ($d_{vm}$+current_vm_num<MAX_TOTAL_VM_NUM)& 
    ($d_{pm}$+current_pm_num<MAX_TOTAL_PM_NUM) ->     
    (current_vm_num=current_vm_num+$d_{vm}$)& 
    (current_pm_num=current_pm_num+$d_{pm}$)& 
    (total_vm_cap=current_vm_num*cap)&
    (total_pm_cap=current_pm_num*cap)&
    (t'=TURN_SYS);
endmodule
\end{lstlisting}

\paragraph{System module.}
Listing~\ref{code_system} shows the PRISM-games encoding of the \textsf{system} module.

\begin{lstlisting}[frame=tb, caption={System module}, label=code_system]
const MIN_PM_NUM, MAX_PM_NUM, MIN_VM_NUM, MAX_VM_NUM, 
    MIN_VM_CAP, MAX_VM_CAP, MIN_PM_CAP, MAX_PM_CAP, 
    STEP_NUM, STEP_CAP;
const INIT_PM_NUM, INIT_VM_NUM, INIT_PM_CAP, INIT_VM_CAP;

module system
pm_num: [1..MAX_PM_NUM] init INIT_PM_NUM;
vm_num: [1..MAX_VM_NUM] init INIT_VM_NUM;
pm_cap: [1..MAX_PM_CAP] init INIT_PM_CAP;
vm_cap: [1..MAX_VM_CAP] init INIT_VM_CAP;

response_time, energy, cost;
settling_time, resource_overshoot, adaptation_frequency;

[] (t=TURN_SYS)&(goal)&(!end) -> (t'=TURN_ENV);
    [increase_pm_num](pm_num<MAX_PM_NUM) -> 
        (pm_num=pm_num+STEP_NUM);
    [decrease_pm_num](pm_num>MIN_PM_NUM) -> 
        (pm_num=pm_num-STEP_NUM);
    [increase_vm_num](vm_num<MAX_VM_NUM) -> 
        (vm_num=vm_num+STEP_NUM);
    [decrease_vm_num](vm_num>MIN_VM_NUM) -> 
        (vm_num=vm_num-STEP_NUM);
    [increase_vm_cap](vm_cap<MAX_VM_CAP) -> 
        (vm_cap=vm_cap+STEP_CAP);
    [decrease_vm_cap](vm_cap>MIN_VM_CAP) -> 
        (vm_cap=vm_cap-STEP_NUM);
endmodule
\end{lstlisting}

%
%
%
 \bibliographystyle{splncs04}
 \bibliography{ArchTradeoffsCloud-bib}

\end{document}